\documentclass[10pt,letterpaper,onecolumn]{article}
\usepackage{arxiv}
\usepackage[T1]{fontenc}
\usepackage{courier}
\usepackage{amsmath,amssymb}
\usepackage[numbers,sort&compress]{natbib}

\usepackage{graphicx}
\usepackage{placeins}
\usepackage{microtype}
\usepackage{bm}
\usepackage{xcolor}
\usepackage{tikz}
\usetikzlibrary{positioning,arrows.meta}
\usepackage[colorlinks=true,linkcolor=black,citecolor=red!80!black,urlcolor=blue!80!black]{hyperref}

\newcommand{\bu}{\mathbf{U}}
\newcommand{\bfflux}{\mathbf{F}}
\newcommand{\bR}{\mathbf{R}}
\newcommand{\bh}{\mathbf{f}}
\newcommand{\bM}{\mathbf{M}}
\newcommand{\be}{\mathbf{e}}
\newcommand{\bc}{\mathbf{c}}
\newcommand{\bmom}{\mathbf{m}}

\newcommand{\R}{\mathbb{R}}

\definecolor{rlmpgreen}{RGB}{0,115,50}

\title{From Fluids to Fields and Solids: Admissibility in Kinetic Modeling}
\author{Christophe Coreixas\thanks{\href{mailto:christophecoreixas@bnbu.edu.cn}{\texttt{christophecoreixas@bnbu.edu.cn}}, \href{mailto:christophe.coreixas@unige.ch}{\texttt{christophe.coreixas@unige.ch}}} \\
  \normalfont\small Institute for Advanced Study, Beijing Normal-Hong Kong Baptist University, Zhuhai 519087, China \\
  \normalfont\small Computer Science Department, University of Geneva, Carouge 1227, Switzerland}
\date{\today}
\renewcommand{\shorttitle}{Admissibility in Kinetic Modeling}
\hypersetup{
  pdftitle={From Fluids to Fields and Solids: Admissibility in Kinetic Modeling},
  pdfauthor={Christophe Coreixas}
}

\begin{document}
\raggedbottom
\setlength{\intextsep}{6pt plus 2pt minus 2pt}
\maketitle

\begin{abstract}
Different physical systems impose different constraints, from positive thermodynamic quantities and bounded material or chemical fractions to relativistic causality and orientation-preserving deformations. However, can a single kinetic modeling strategy satisfy such diverse requirements without being redesigned for each governing equation? 
This work addresses this question through a vectorial kinetic framework in which discrete populations encode the complete macroscopic state and its physical fluxes.
When needed, geometric quasilinearization limits nonequilibrium relaxation to preserve physical admissibility while avoiding unnecessary numerical dissipation. Additional operators account for source terms like reactions, material coupling, and field constraints.
Applications to shock-bubble interactions, detonations, magnetohydrodynamics, relativistic flows, nonlinear electromagnetism, and solid mechanics demonstrate the versatility of this common kinetic construction. Combined with physics-dependent constraints and efficient GPU execution, the framework paves the way for accurate, robust, and efficient multiphysics simulations.
\end{abstract}

\section{Introduction}
Physical admissibility takes different forms across physics: positive thermodynamic quantities, bounded fractions, relativistic causality, solenoidal magnetic fields, and orientation-preserving deformations. Conservation alone does not guarantee these properties, because shocks and other nonlinear phenomena can drive a numerical solution outside its physical domain, and numerical methods should prevent this~\cite{zhang2010positivity,guermond2016invariant,wu2023geometric,wu2025review}.

Interestingly, compressible fluids, magnetohydrodynamics, electromagnetic fields, and elastic solids share a common hyperbolic balance-law structure. Their convective fluxes determine wave propagation, while diffusion, reactions, material coupling, and other model-specific processes enter through additional operators. The question is whether a common transport strategy can respect constraints that normally lead to separate numerical formulations.

Vectorial kinetic relaxation schemes provide a natural starting point~\cite{jin1995relaxation,bouchut1999construction,aregba2000discrete,graille2014approximation,dubois2014simulation}. In vectorial lattice Boltzmann methods (VLBM), each population carries the complete macroscopic state and its physical fluxes. 
Classical relaxation nevertheless faces a trade-off: first-order accurate VLBM are robust but dissipative, whereas higher-order accurate VLBMs require additional stabilization strategies close to discontinuities~\cite{bellotti2022multidim,bellotti2025fourth}. 
Wissocq, Liu, and Abgrall~\cite{wissocq2025positive} addressed this problem for the Euler equations using facewise relaxation, which adds dissipation only where needed while retaining second-order accuracy in smooth regions.

This work extends the admissibility-based strategy beyond the Euler equations, making physical constraints the cornerstone of a general vectorial kinetic framework for fluids, fields, and solids. It retains the collision-streaming update for efficiency while adapting the state, fluxes, admissible set, face limiter, source treatment, and compatibility conditions to each system. The framework accurately and robustly handles a wide range of challenging physical regimes, thereby providing a blueprint for efficient kinetic multiphysics simulations.

\section{From macroscopic to kinetic transport}
In $d$ spatial dimensions, the systems considered here read
 \begin{equation*}
\partial_t\bu+\sum_{\beta=1}^{d}\partial_\beta\bfflux_\beta(\bu)
 =\bR[\bu],
\end{equation*}
where $\bu\in\R^N$ is the vector state, $\bfflux_\beta$ its flux along Cartesian direction $\beta$, and $\bR[\bu]$ includes additional processes such as reactions, forcing, and nonconservative coupling when present.
Physical constraints define a convex admissible set $G$ containing all meaningful states~\cite{wu2023geometric}.

States $\bu$ are represented by a kinetic model defined on a $D_dQ_{2d+1}$ lattice with one rest velocity, $\bc_0=0$, and opposite velocities $\bc_{\beta\pm}=\pm a\be_\beta$ along each Cartesian direction. Here $\be_\beta$ is the corresponding unit vector, while the kinetic speed $a>0$ is uniform during each time step and follows from the characteristic wave-speed bounds~\cite{wissocq2025positive}. Each vector population $\bh_k$ carries the macroscopic state, recovered as $\bu=\sum_{k=0}^{2d}\bh_k$.

As in standard LBM~\cite{kruger2017lbm}, each vector population is transported along its discrete velocity, $\bc_k$, and relaxes toward equilibrium:
\begin{equation}
 \partial_t\bh_k+\bc_k\!\cdot\!\nabla\bh_k
 =\omega[\bM_k(\bu)-\bh_k],
 \label{eq:kinetic}
\end{equation}
where $\omega>0$ is the relaxation frequency and $\bM_k$ the equilibrium population. To recover the governing conservation laws, the equilibrium populations must satisfy the moment conditions
\begin{equation}
 \sum_{k=0}^{2d} \bM_k=\bu,\qquad
 \sum_{k=0}^{2d} c_{k,\beta}\bM_k=\bfflux_\beta(\bu),
 \label{eq:conditions}
\end{equation}
where $c_{k,\beta}$ is the $\beta$-component of $\bc_k$. On the chosen lattice, these conditions give
\begin{equation}
 \bM_0=w_0\bu,\quad
 \bM_{\beta\pm}=w\bu\pm\frac{\bfflux_\beta(\bu)}{2a},\quad
 w=\frac{1-w_0}{2d},
 \label{eq:equilibria}
\end{equation}
where $w_0$ and $w$ are the weights of the rest and moving populations. 
The zeroth moment makes collision conservative, while the first recovers the macroscopic fluxes. Different systems are therefore represented by changing their states and fluxes without changing the kinetic formulation.

Time integration separates collision from streaming in the kinetic equation~\eqref{eq:kinetic}.
For a moving population crossing face $\sigma$, postcollision populations are defined as
\begin{equation}
\begin{aligned}
\bh_k^{coll} &= \bh_k - \omega_\sigma(\bh_k-\bM_k) \\
             &= \bM_k - \theta_\sigma(\bh_k-\bM_k),
\end{aligned}
\label{eq:collision}
\end{equation}
where $\omega_\sigma=1+\theta_\sigma$ and $0\le\theta_\sigma\le1$. 
The parameter $\theta_\sigma$ plays a central role in enforcing admissibility while controlling numerical dissipation. 
$\theta_\sigma=1$ gives the nondissipative, second-order limit, whereas $\theta_\sigma=0$ fully equilibrates the populations and recovers the robust, first-order scheme~\cite{wissocq2025positive}. Conservation follows by sharing $\theta_\sigma$ across each face and adjusting the rest population so that $\sum_k\bh_k^{coll}=\bu$. Collision thus changes dissipation without changing the conserved state.

After collision, streaming shifts the postcollision populations by one cell along their discrete velocities. Their sum then reconstructs the next macroscopic state:
\begin{equation}
\begin{aligned}
\bh_{k,j+\bc_k/a}^{n+1} &= \bh_{k,j}^{coll},\\
\bu_j^{n+1} &= \sum_{k=0}^{2d}\bh_{k,j}^{n+1},
\end{aligned}
\label{eq:streaming}
\end{equation}
where $j$ denotes the cell index and $a\Delta t=\Delta x$ ensures exact streaming.

The macroscopic equations supply the state, fluxes, and wave-speed bounds used to construct the equilibria and kinetic speed. Collision controls the nonequilibrium contribution through $\theta_\sigma$, while streaming transports the populations and reconstructs $\bu^{n+1}$. Additional physics either modifies the face states before limiting, updates and synchronizes the populations locally, or requires compatible field and geometric treatments~\cite{SM}. The remaining challenge is to choose $\theta_\sigma$ so that $\bu^{n+1}\in G$.

\section{Ensuring admissibility}
For a face $\sigma$ normal to direction $\beta$, let $\bu_L$ and $\bu_R$ be the states on its two sides. The associated Lax-Friedrichs intermediate state is~\cite{lax1954weak}
\begin{equation}
 \bu_\sigma^\star=\frac{\bu_L+\bu_R}{2}
 -\frac{\bfflux_\beta(\bu_R)-\bfflux_\beta(\bu_L)}{2\kappa},
 \label{eq:pair}
\end{equation}
where $\kappa=2aw$ is the effective relaxation speed~\cite{wissocq2025positive}. 
At each step, $a$ is chosen so that $\kappa\ge\lambda_{\max}$, while $a\Delta t=\Delta x$ sets $\Delta t$. If the underlying transport preserves $G$, then $\bu_\sigma^\star\in G$. The nonequilibrium flux correction is
\begin{equation}
 \Delta\bfflux_\sigma=a[\bM_{\beta+}(\bu_L)-\bh_{\beta+,L}
 +\bh_{\beta-,R}-\bM_{\beta-}(\bu_R)].
 \label{eq:correction}
\end{equation}
The resulting oriented states
$\bu_\sigma^{L,R}=\bu_\sigma^\star\mp
\theta_\sigma\Delta\bfflux_\sigma/\kappa$
give the macroscopic update
\begin{equation}
 \bu_j^{n+1}=(2w_0-1)\bu_j^n
 +2w\sum_{\beta=1}^{d}
 (\bu_{j+\be_\beta/2}^{L}+\bu_{j-\be_\beta/2}^{R}).
 \label{eq:decomp}
\end{equation}

The rest population is essential not for moment recovery, but for preserving the invariant domain. For $1/2\le w_0<1$, Eq.~\eqref{eq:decomp} is a convex combination of the cell and limited face states, so their admissibility implies $\bu_j^{n+1}\in G$~\cite{wissocq2025positive}. Without the rest population, $w_0=0$ and the prefactor of $\bu_j^n$ becomes negative. The update is no longer convex, so admissible face states no longer guarantee an admissible cell state and nonlinear instabilities commonly follow in the regimes of interest.

At each face, $\theta_\sigma\in[0,1]$ is chosen so that both oriented face states remain in $G$. They coincide with the admissible Lax-Friedrichs state when $\theta_\sigma=0$. Increasing $\theta_\sigma$ retains more of the nonequilibrium correction, so its largest admissible value leads to the least dissipative update compatible with the physical constraints.
The question is how to determine $\theta_\sigma$ when the admissibility condition is nonlinear.

Geometric quasilinearization (GQL) replaces the nonlinear constraint by an equivalent set of linear constraints~\cite{wu2023geometric}. At each boundary state $\bu^\ast$, a tangent plane with inward normal $\mathbf n^\ast$ separates physical from nonphysical states. A state is thus admissible if it lies on the physical side of every such plane:
\begin{equation}
G=\{\bu:(\bu-\bu^\ast)\cdot\mathbf n^\ast>0,
\ \forall\bu^\ast\in\Gamma_G\},
\label{eq:gql}
\end{equation}
where $\Gamma_G$ denotes the boundary of the admissible set. While this might sound complicated to include in the kinetic framework, in practice the oriented face states depend linearly on $\theta_\sigma$, so each constraint provides an upper bound on this coefficient. The bound is analytical for Euler-like constraints and obtained by bisection for the other nonlinear constraints. 

At low resolution, a relaxed local maximum-principle (RLMP) limiter retains the robustness of strict LMP limiting while reducing its excessive numerical dissipation. RLMP slightly enlarges the local bounds, and the shared coefficient $\theta_\sigma$ is chosen as the smallest physical-admissibility (or RLMP) bound obtained for the two oriented states~\cite{wissocq2025positive}. Model-specific definitions are given in the Supplementary Material~\cite{SM}.

\section{Generalization across physics}
Despite involving different variables, the fluid models considered here share a common admissible structure. Let $b_\ell(\bu)$ collect additional scalar bounds, and $\widetilde E(\bu)$ be an effective energy obtained by removing or adding the appropriate material, chemical, or magnetic contribution. Their domains become
\begin{equation}
G_{\rm F}=
\{\bu:\rho>0,\quad b_\ell(\bu)\ge0,\quad
\widetilde E(\bu)-\mathcal K>0\},
\label{eq:fluidG}
\end{equation}
where $\mathcal K=|\bmom|^2/(2\rho)$ is the kinetic-energy density, $b_\ell$ imposes bounds such as nonnegative partial densities or bounded fractions, and $\widetilde E-\mathcal K$ is the positive thermodynamic energy margin.

For the perfect-gas Euler equations, $\bu=(\rho,\bmom,E)^T$, no additional bounds are required, and $\widetilde E=E$. Equation~\eqref{eq:fluidG} then reduces to $\rho>0$ and $E-\mathcal K>0$, which ensure positive density and pressure for $\gamma>1$~\cite{wissocq2025positive}.

The Allaire-Clerc-Kokh five-equation model is used to describe two compressible materials in mechanical equilibrium~\cite{allaire2002five}. Its state is $\bu=(r_1,r_2,\bmom,H,\alpha)^T$, where $r_i=\alpha_i\rho_i$ are the partial densities, $\rho=r_1+r_2$, $\alpha=\alpha_1=1-\alpha_2$ is the volume fraction, and $H=E-B(\alpha)$ is the stiffened-gas energy shift. In Eq.~\eqref{eq:fluidG}, the additional bounds are
$r_1\ge0$, $r_2\ge0$, $\alpha\ge0$, and $1-\alpha\ge0$, while
\begin{equation*}
\widetilde E=H+\Phi(\alpha),
\end{equation*}
where $\Phi$ depends on the material parameters~\cite{SM}. The condition $\widetilde E-\mathcal K>0$ is equivalent to $p+p_{\infty,\mathrm{mix}}>0$, and thus allows negative pressure while preserving thermodynamic admissibility.

Reactive flow uses $\bu=(\rho,\bmom,E,r)^T$, with product density $r=\rho Y$ and mass fraction $Y$.
The bounds $r\ge0$ and $\rho-r\ge0$ are equivalent to $0\le Y\le1$, while the chemical-energy shift is
\begin{equation}
\widetilde E=E+Qr,
\end{equation}
where $Q$ is the heat release. The common domain~\eqref{eq:fluidG} therefore preserves positive density, bounded product mass fraction, and positive thermal energy during transport.

For ideal magnetohydrodynamics (MHD), $\bu=(\rho,\bmom,\mathbf B,E)^T$, where $\mathbf B$ is the magnetic field. No additional scalar bounds are required. Setting
\begin{equation}
\widetilde E=E-\frac{|\mathbf B|^2}{2}
\end{equation}
gives a positive internal-energy margin after subtracting the kinetic and magnetic contributions. In addition, Powell terms are incorporated into the face states before limiting to maintain a positivity-compatible formulation and transport numerical divergence errors with the flow~\cite{powell1999mhd,wu2018positivity}.

Relativistic hydrodynamics (RHD) does not follow the classical energy decomposition because admissibility must also enforce causality. Its conservative state is $\bu=(D,\bmom,E)^T$, where $D=\rho W$ is the relativistic mass density, $\rho$ the rest-mass density,
$W=1/\sqrt{1-|\mathbf v|^2/c_l^2}$ the Lorentz factor, and $c_l$ the speed of light. Its admissible domain is
\begin{equation}
G_{\rm RHD}=
\left\{\bu:D>0,\:
E>\sqrt{(Dc_l^2)^2+(c_l|\bmom|)^2}\right\}
\label{eq:rhdG}
\end{equation}
and for the ideal-gas equation of state, these two inequalities ensure $\rho>0$, $p>0$, and $|\mathbf v|<c_l$~\cite{wu2015high}.

Electromagnetic fields are unrestricted in sign, but material variables may not be. Non-linear Kerr-Debye electromagnetism uses $\bu=(\mathbf D,\mathbf B,\chi)^T$, with electric displacement $\mathbf D$, magnetic field $\mathbf B$, and relaxing susceptibility $\chi$. Its admissible domain is
\begin{equation}
G_{\rm KD}=\{\bu:\chi\ge0\}.
\label{eq:kerrDebyeG}
\end{equation}
For $\varepsilon>0$, $\chi\ge0$ keeps the effective permittivity $\varepsilon+\chi$ positive and the constitutive relation invertible. This bound is preserved by the face limiter during transport and by the local Debye update, after which the populations are synchronized~\cite{huang2017kerrdebye}. A compatible field update separately controls the Gauss constraints~\cite{SM}.

In solid mechanics, finite-strain elasticity relies on $\bu=(\mathbf p,\mathbf F,\mathbf H,J)^T$, where $\mathbf p$ is the material momentum, $\mathbf F$ the deformation gradient, $\mathbf H=\operatorname{cof}\mathbf F$, and $J=\det\mathbf F$. The admissible domain reads
\begin{equation}
G_{\rm el}^{\rm nl}=\{\bu:J>0\},
\label{eq:nonlinearElasticG}
\end{equation}
where the condition $J>0$ preserves material orientation and excludes collapse ($J=0$) or inversion ($J<0$). The face limiter preserves this inequality, while a compatible geometric update controls the relations between $\mathbf F$, $\mathbf H$, and $J$~\cite{SM}.

\section{Numerical evidence}
Having established how different physical models enter the same kinetic construction, this framework is now assessed in challenging regimes where standard (V)LBM formulations often lose robustness or physical admissibility.
All simulations are implemented with standard C++ parallel algorithms in the STLBM framework, allowing the same source code to target multicore CPUs and GPUs~\cite{latt2021stlbm}. On an NVIDIA RTX 5090 GPU, they complete within seconds to minutes using single precision.

\subsection{Shock-bubble interaction}
\begin{figure}[!htbp]
\centering
\includegraphics[width=0.72\linewidth]{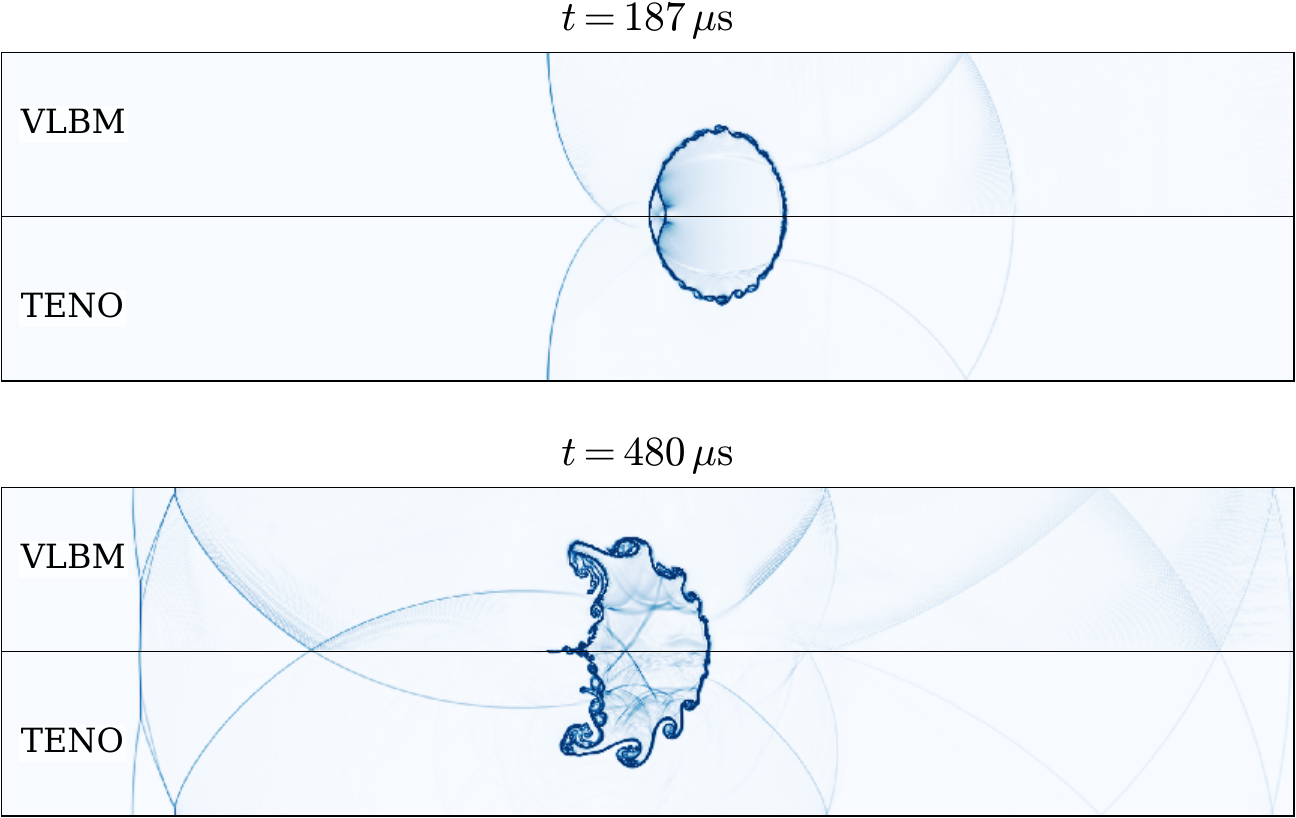}
\caption{Air-R22 shock-bubble interaction. Numerical schlieren fields at $187\,\mu$s (top) and $480\,\mu$s (bottom) after shock contact.}
\label{fig:shock_bubble}
\end{figure}

An incident Mach-$1.22$ shock impinging on an R22 bubble in air is partially reflected and transmitted because of the acoustic-impedance mismatch between the two gases. The transmitted wave compresses the R22, while the resulting pressure loading accelerates and deforms the interface. Because pressure and density gradients are not aligned, the shock also generates vorticity along the interface, which subsequently causes jetting and roll-up.
Figure~\ref{fig:shock_bubble} shows that VLBM recovers the shock structures and interface deformation in close agreement with the fifth-order TENO scheme~\cite{li2024tenothinc}.


\subsection{Cellular detonation}
\begin{figure}[!htbp]
\centering
\includegraphics[width=0.72\linewidth]{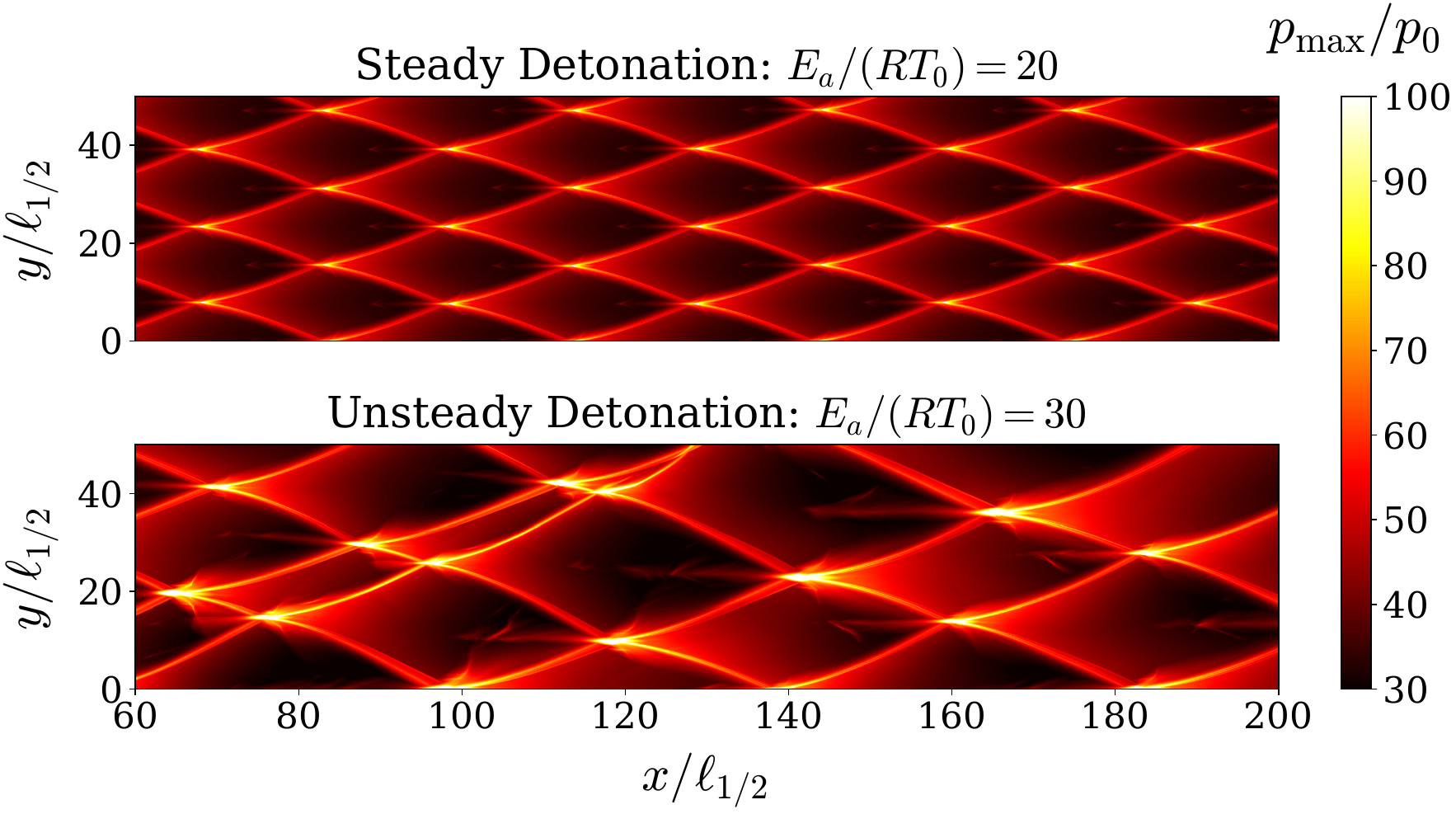}
\caption{Numerical soot foils showing the trajectories of triple points along cellular detonation fronts. The half-reaction length $\ell_{1/2}$ is the distance from the leading shock to the location at which half of the reactant has been consumed.}
\label{fig:detonation}
\end{figure}

A self-sustained detonation results from the coupling between a leading shock and the exothermic reactions occurring behind it. In two dimensions, transverse waves repeatedly interact with the leading front, generating moving triple points whose trajectories form a characteristic cellular pattern. The regularity of this pattern strongly depends on the activation energy. At $E_a/(RT_0)=20$, the triple points follow nearly periodic trajectories and produce regular cells, whereas increasing the activation energy to $30$ leads to irregular trajectories and cells of varying size (Figure~\ref{fig:detonation}). VLBM accurately recovers this transition, consistently with the reference results of Wissocq et al.~\cite{wissocq2023detonation}.

\subsection{Magnetohydrodynamics} 
\begin{figure}[!htbp]
\centering
\includegraphics[width=0.53\linewidth]{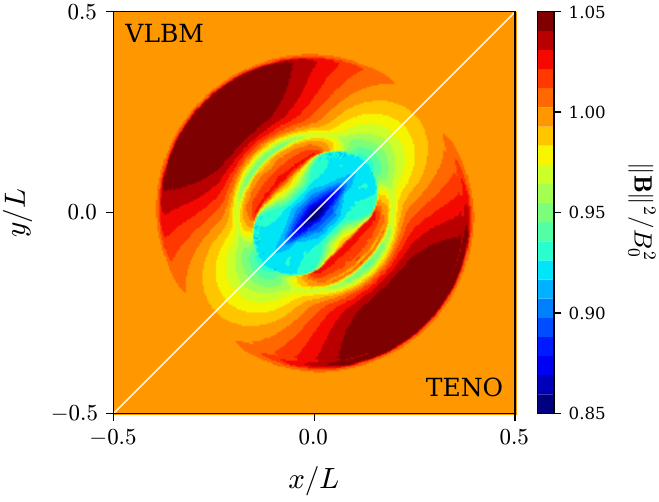}
\caption{Normalized magnetic pressure,
$\bigl(\lVert\mathbf B\rVert^2/2\bigr)/(B_0^2/2)
=\lVert\mathbf B\rVert^2/B_0^2$,
at $t=0.001$ for the extreme-low-$\beta_p$ blast in an oblique magnetic field. $B_0$ is the magnitude of the initial magnetic field.
}
\label{fig:mhd_blast}
\end{figure}

An initially overpressurized region expands into a plasma permeated by a strong oblique magnetic field. In this extreme-low-$\beta_p$ regime, motion parallel to the background field $\mathbf B_0$ encounters little magnetic resistance, whereas transverse expansion compresses and bends the field lines. The blast therefore elongates along $\mathbf B_0$ instead of remaining circular. Magnetic flux is expelled from the expanding core, producing a central region of reduced magnetic pressure, and accumulates in the surrounding compressed layers, where the magnetic pressure is enhanced. Figure~\ref{fig:mhd_blast} shows that VLBM reproduces the position and amplitude of these structures in close agreement with the fifth-order TENO scheme~\cite{fu2016teno}.

\subsection{Relativistic flows} 
\begin{figure}[!htbp]
\centering
\includegraphics[width=0.50\linewidth]{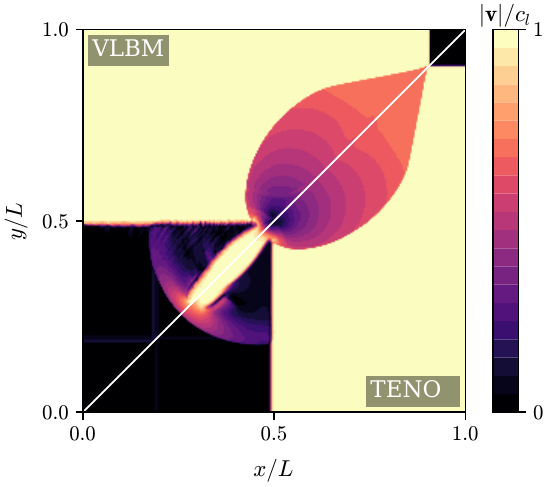}
\caption{Relativistic four-quadrant Riemann problem. Normalized fluid speed $|\mathbf v|/c_l$ at $t=0.4$.}
\label{fig:rhd_quadrant}
\end{figure}

At velocities approaching the speed of light, the Lorentz factor couples the fluid momentum and energy strongly, so that shocks propagating from neighboring quadrants modify and deflect one another. In the 2D Riemann problem considered here, four initially uniform states, with velocities reaching \(0.99c_l\), generate shocks, contact discontinuities, and shear layers that interact near the center of the domain~\cite{delzanna2002central}. These interactions bend the wavefronts and redirect the flow, producing a narrow high-velocity region bounded by strong compression and shear. Figure~\ref{fig:rhd_quadrant} shows that VLBM captures the locations and shapes of the main waves obtained with the fifth-order TENO scheme, although its stronger numerical dissipation slightly smooths the smaller-scale structures in the lower-left quadrant.

%

\subsection{Nonlinear electromagnetism}
\begin{figure}[!htbp]
\centering
\includegraphics[width=0.52\linewidth]{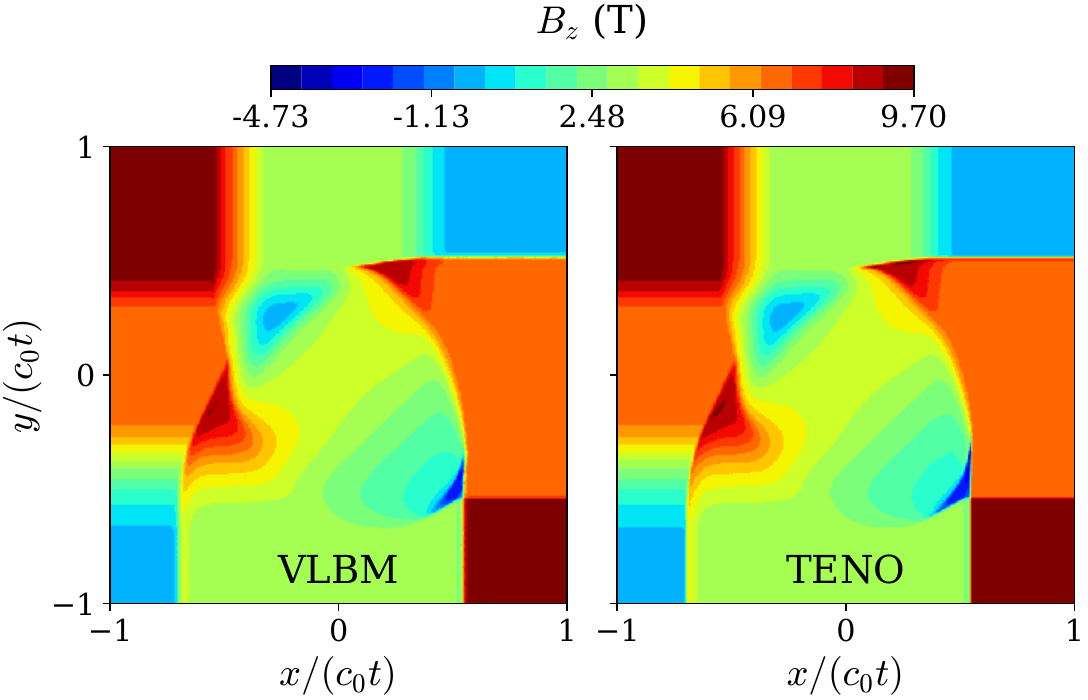}
\caption{Out-of-plane magnetic field $B_z$ at $t=10\,\mathrm{fs}$ for the finite-response Kerr-Debye extension of the Aregba-Driollet quadrant benchmark. $c_0$ denotes the speed of light in vacuum.}
\label{fig:nonlinear_em_quadrant}
\end{figure}

The instantaneous-Kerr quadrant benchmark of Aregba-Driollet~\cite{aregba2015kerr}, whose original formulation is examined in~\cite{SM}, is extended here to a finite-response Kerr-Debye dielectric, in which the susceptibility $\chi$ evolves toward its field-dependent equilibrium over a finite relaxation time. The initial states combine a magnetic-field ratio of $10^3$ with a susceptibility ratio of $10^4$, producing strongly interacting curved fronts and sharp gradients while directly testing the constraint $\chi\geq0$. Without limiting, $\chi$ becomes negative and the simulation fails, whereas positivity preservation alone produces oscillations. Figure~\ref{fig:nonlinear_em_quadrant} shows that RLMP-VLBM preserves admissibility and closely reproduces the wave structures and front locations obtained with TENO5.

\subsection{Solid mechanics}
\begin{figure}[!htbp]
\centering
\includegraphics[width=0.58\linewidth]{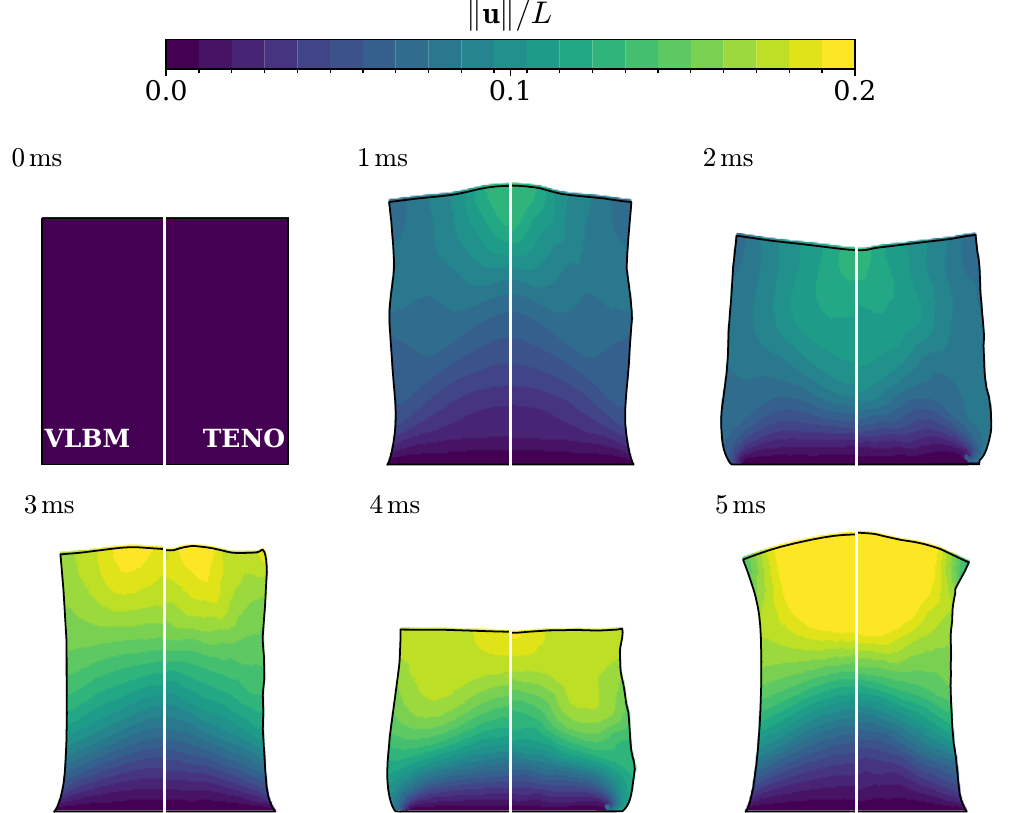}
\caption{Clamped hyperelastic plate. Time evolution of the normalized displacement magnitude $\|\mathbf u\|/L$.}
\label{fig:solid_bonet_plate}
\end{figure}

Here, a square hyperelastic plate is initialized with a uniform upward velocity $\mathbf v=(0,500)\,\mathrm{m\,s^{-1}}$~\cite{Bonet2015}. The lower edge is fully clamped, whereas the remaining boundaries are traction free. This incompatibility launches finite-strain elastic waves that produce alternating vertical stretching, lateral contraction, and relaxation of the plate. Figure~\ref{fig:solid_bonet_plate} compares the normalized displacement magnitude $\|\mathbf u\|/L$ obtained with VLBM and an independent TENO solver, where $L$ is the initial plate length. VLBM accurately reproduces the time evolution of the displacement field within the plate, notably the complex interaction of the compression and dilation waves with boundaries, with only small discrepancies observed at $t=5\,\mathrm{ms}$.

\FloatBarrier

\section{Conclusion}
This work establishes physical admissibility as a unifying principle for kinetic multiphysics. A single collision-streaming architecture covers fluids, fields, and solids by combining least-dissipative facewise relaxation with model-specific source and compatibility treatments. Comparisons with independent high-order methods demonstrate accuracy and robustness in demanding regimes where standard (V)LBM formulations often lose admissibility. The resulting GPU-portable framework provides a practical blueprint for extending kinetic methods across physics.

\section*{Acknowledgments}
Financial support from the BNBU Research Fund No.~UICR0700094-24, ``GPU-accelerated multidisciplinary methods for industrial computational fluid dynamics'', is gratefully acknowledged.


%

\end{document}